\documentclass[final,5p,twocolumn,sort&compress]{elsarticle}
\usepackage{amsmath,amssymb}
\usepackage{graphicx}
\usepackage{xcolor}
\usepackage[switch]{lineno}
\usepackage{hyperref}
\newcommand{\gsavg}[1]{\langle #1\rangle_0}
\newcommand{\evavg}[1]{\langle #1\rangle}
\newcommand{\Var}{\operatorname{Var}}
\newcommand{\Cov}{\operatorname{Cov}}
\newcommand{\rv}{\boldsymbol{r}}
\newcommand{\rperp}{r_{\perp}}
\newcommand{\pone}{p^{(1)}}
\newcommand{\ptwo}{p^{(2)}}
\newcommand{\hzero}{h_0}
\newcommand{\hzeronull}{h_0^{\rm null}}
\newcommand{\dmin}{d_{\min}}
\newcommand{\Qzero}{Q_0}
\newcommand{\Qperp}{Q_\perp}
\newcommand{\Rm}{R_{\rm m}}
\newcommand{\mzero}{m_0}
\newcommand{\Varone}{\operatorname{Var}_1}
\newcommand{\Ccorr}{C}
\newcommand{\Qtwozero}{Q_{20}}
\newcommand{\Ehat}{\hat{\mathcal{E}}}
\newcommand{\Rhat}{\hat{R}}
\newcommand{\Bsig}{\mathfrak{B}}
\newcommand{\Bzero}{\mathfrak{B}_0}
\newcommand{\Bzeroperp}{\mathfrak{B}_{0\perp}}
\newcommand{\Rperp}{R_\perp}
\newcommand{\Nch}{N_{\rm ch}}
\newcommand{\meanpt}{\langle\langle p_T\rangle\rangle}
\newcommand{\dptdpt}{\langle\delta p_T\delta p_T\rangle}
\newcommand{\ktwo}{k_2}
\newcommand{\kappaR}{\kappa_R}

\newcommand{\wnuc}{w}
\newcommand{\snn}{\sqrt{s_{\rm NN}}}
\newcommand{\abinitio}{\textit{ab initio}}
\newcommand{\Osixteen}{${}^{16}$O}

\journal{Physics Letters B}

\begin{document}

\begin{frontmatter}

\title{Two-body radial correlations in light nuclei and mean transverse momentum fluctuations in fixed-target nucleus--nucleus collisions}

\author[ccnu,bielefeld]{Xiang Fan}
\author[bielefeld]{Nicolas Borghini}
\nonumnote{\hspace*{-1.8em}\texttt{xiang.fan@uni-bielefeld.de},\\\texttt{borghini@physik.uni-bielefeld.de}}
\address[ccnu]{Institute of Particle Physics and Key Laboratory of Quark and Lepton Physics (MOE), Central China Normal University, Wuhan, Hubei, 430079, China}
\address[bielefeld]{Fakult\"at f\"ur Physik, Universit\"at Bielefeld, D-33615 Bielefeld, Germany}

\begin{abstract}
We study the possibility to probe the radial (monopole) component of nuclear two-body correlations, associated with quantum fluctuations of the nucleus size, via measurements of transverse-momentum fluctuations in high-energy nucleus--nucleus collisions.
Using different sets of \abinitio{} configurations of \Osixteen,
we isolate long-range two-nucleon radial correlations from the size fluctuations:
Nuclear lattice effective field theory (NLEFT) and variational Monte Carlo (VMC)
predict radial correlations of opposite sign.
This monopole component of intra-nuclear correlations
results in event-by-event fluctuations of the transverse size
of the initial state of lead-oxygen collisions.
We simulate fixed-target Pb+O collisions at $\snn = 70.9$~GeV
with a hybrid McDIPPER + CLVisc + SMASH model
that gives a fair description of the LHCb Pb+Ne and Pb+Ar flow data,
and study the fluctuations of the event-averaged transverse momentum $p_T$
within the LHCb acceptance.
We show that NLEFT and VMC configurations lead to sizable differences
of order 20\% in the mean-$p_T$ fluctuations.
This demonstrates that mean-$p_T$ fluctuations
are a promising probe of the monopole component of two-body nuclear correlations,
complementary to low-energy spectroscopy.
\end{abstract}

\end{frontmatter}

\section{Introduction}

High-energy collisions of nuclei take an instantaneous snapshot of the nucleon positions and can thus be used to study the structure of nuclear ground states. This idea was first applied to the deformation and triaxiality of heavy nuclei~\cite{Giacalone:2019pca,Bally:2021qys,Jia:2021tzt,Jia:2022ozr,STAR:2024wgy,STAR:2025elk}.
More recently it was extended to light nuclei for which \abinitio{} calculations exist, and tested at the LHC with anisotropic flow data from O+O and Ne+Ne collisions~\cite{ALICE:2025luc,CMS:2025tga,ATLAS:2025nnt} and fixed-target Pb+Ne and Pb+Ar collisions~\cite{LHCb:2025ixz}.
From the perspective of low-energy nuclear structure, the question has been raised as to which properties of a rotationally invariant ground state these observables correspond to~\cite{kngg-1ccb}.
One formulation that does not rely on intrinsic shapes is that final-state multiparticle correlations reflect the many-body correlation functions of the ground state,
in which the two-body density can be expanded in harmonics~\cite{Giacalone:2023hwk,Duguet:2025hwi,Blaizot:2025scr,Blaizot:2025bfu,Bofos:2026huw,Mehrabpour:2026yuc,Ding:2026foi}.

In this harmonic spectrum, the angular components with $n\ge2$ determine anisotropic flow and have been studied extensively,
including studies that start from light-nucleus configurations to examine how deformation, clustering and short-range correlations affect the initial geometry, anisotropic flow and mean transverse momentum (mean-$p_T$) fluctuations~\cite{Broniowski:2013dia,Giacalone:2024luz,Zhang:2024vkh,Liu:2025uks,Liu:2026qdp,Mehrabpour:2025ogw}.
The differences in initial size among configurations and the resulting mean-$p_T$ fluctuations have often been ascribed to the angular correlations brought by clustering and deformation and to short-range correlations in the nucleon-pair separation~\cite{Zhang:2024vkh,Liu:2025uks,Li:2025bdn}.
Besides these angular correlations, there is also the equal-time quantum fluctuation of the nucleus size.
Its variance is, from the viewpoint of low-energy nuclear structure, the non-energy-weighted isoscalar monopole sum rule $\mzero$~\cite{Porro:2024pdn,Bonaiti:2025euf},
and the fluctuation part which is not determined by the one-body density profile is the monopole ($\ell=0$, radial) component of the two-body correlations.
In a nuclear collision, fluctuations of the initial transverse size are converted by the dynamical response into event-by-event fluctuations of the mean transverse momentum~\cite{Broniowski:2009fm,Bozek:2012fw,Schenke:2020uqq,Zhou:2025bwu,ALICE:2014gvd},
and data from ultracentral Pb+Pb collisions at the LHC~\cite{ATLAS:2024jvf} have been related to the zero-point fluctuations of the size of heavy nuclei~\cite{Alqahtani:2026edr,Blaizot:2026ipf}.

This work addresses the question of the size and sign of two-body radial correlations and their impact on the mean-$p_T$ fluctuations for the first time with a lighter nucleus, namely \Osixteen.
We compare three sets of \abinitio{} configurations with a spherical Woods--Saxon reference;
the configurations come from nuclear lattice effective field theory (NLEFT), from variational Monte Carlo (VMC) calculations, and from the projected generator coordinate method (PGCM).
We split the fluctuation of the nuclear size into a one-body and a two-body term
and introduce a dimensionless radial correlation strength that is the counterpart of the angular harmonic strengths.
The two-body radial correlations of the NLEFT and VMC configurations have opposite signs and extend over the whole nucleus;
neither the short-range repulsion nor the cluster references considered here produce this behaviour.
To examine whether it survives to the final state of the evolution of a nuclear collision, we simulate fixed-target $^{208}$Pb+\Osixteen{} collisions at $\snn=70.9$~GeV.\footnote{The injection of oxygen in the LHCb fixed-target programme has not yet been possible for operational reasons, yet an oxygen target is under consideration for the future~\cite{LHCb:2025ixz,Giacalone:2024ixe}.}
In central collisions the $^{208}$Pb nucleus is approximately a smooth background,
and in an idealised picture the transverse size of the fireball carries the imprint of the size fluctuations of the \Osixteen{} nucleus only.
The simulations use a hybrid McDIPPER + CLVisc + SMASH model chain, which is calibrated on Au+Au and LHCb Pb+Ne and Pb+Ar data.
In central Pb+O collisions, the mean-$p_T$ fluctuations obtained with the NLEFT and VMC configurations differ by about $20\%$.

\section{Radial two-body correlations in \Osixteen}
\label{sec:structure}

The input to the nuclear structure analysis of this section and to the collision simulations below consists of three \abinitio{} ensembles of \Osixteen{} nucleon configurations from NLEFT, VMC and PGCM, also used in other studies of high-energy collisions~\cite{Giacalone:2024luz,Zhang:2024vkh,Liu:2025uks}.
As a reference, we also produce a set of oxygen nuclei from nucleons drawn from a spherical Woods--Saxon (WS) distribution.

The NLEFT ensemble derives from a minimal pionless effective-field-theory Hamiltonian with Wigner SU(4) symmetry~\cite{Lu:2018bat} on a periodic lattice of eight sites in each direction with a spacing of 1.315~fm;
Euclidean-time evolution combined with the pinhole algorithm~\cite{Elhatisari:2017eno} samples the nucleon coordinates of the many-body ground state~\cite{Giacalone:2024luz,Summerfield:2021oex}.
We retain the $11\,414$ configurations with positive weight. Following Refs.~\cite{Giacalone:2024luz,Fan:2025sfd}, each nucleon is positioned randomly with a uniform distribution within its lattice cell,
and the positions are redrawn whenever two nucleons come closer than 0.5~fm.
The VMC ensemble~\cite{Lim:2018huo}, available with the PHOBOS Glauber Monte Carlo package~\cite{Loizides:2014vua}, consists of 6000 coordinate-space configurations
sampled directly from a variational many-body trial wave function optimised for local chiral two- plus three-nucleon interactions at N$^2$LO
with a coordinate-space cutoff of $1.0$~fm~\cite{Lonardoni:2017hgs,Lonardoni:2018nob}.
The PGCM framework~\cite{Frosini:2021fjf,Frosini:2021sxj,Frosini:2021ddm} employs a chiral interaction at N$^3$LO~\cite{Huther:2019ont};
since it does not directly provide correlated samples of the many-body nucleon coordinates, the $20\,000$ configurations used here are taken from the clustered sampling of Ref.~\cite{Giacalone:2024luz}:
starting from the one-body density of a particle-number-projected Hartree--Fock--Bogoliubov state at the average deformation, which shows four clusters in a tetrahedral arrangement,
space is divided into four regions, in each of which two protons and two neutrons are drawn.
These configurations are here rotated randomly in three dimensions, and nucleon pairs closer than $0.5$~fm are moved apart.
Eventually, $20\,000$ WS configurations are sampled independently from a spherical three-parameter Fermi density with half-density radius $2.608$~fm, diffuseness $0.513$~fm, and central-density parameter $-0.051$~\cite{DeVries:1987-3pf}, rejecting the whole configuration when two nucleons are closer than $\dmin=0.5$~fm, and refitting the input parameters to ensure that the target one-body density is preserved~\cite{Broniowski:2010jd}.

All four ensembles are analysed in the centre-of-mass frame and treated as isotropically oriented.
To keep a common minimum inter-nucleon distance $\dmin=0.5$~fm in the structure analysis of this section, VMC nucleon pairs closer than $0.5$~fm are moved apart as well.

\begin{figure*}[t]
  \centering
  \includegraphics[width=0.6\textwidth]{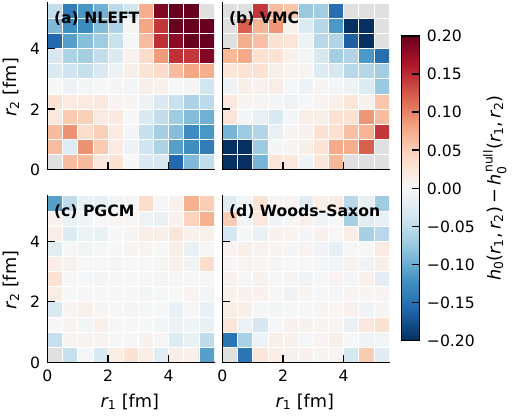}
  \caption{Two-body radial correlations in the four \Osixteen{} ensembles. Shown is $\hzero(r_1,r_2)-\hzeronull(r_1,r_2)$, where $r_1$ and $r_2$ are the distances of the two nucleons from the centre of mass, $\hzero=\ptwo/(\pone\pone)-1$ is evaluated with $\ptwo$ averaged over the directions of the two nucleons, and $\hzeronull$ is the same quantity for the independent-nucleon benchmark (recentered independent nucleons with the same one-body density). Red (blue) cells indicate pairs found more (less) often than for independent nucleons; the colour scale saturates at $\pm 0.20$. The cells are $0.5$~fm wide, and cells with a statistical uncertainty larger than $0.08$ are shown in grey. All configurations have a minimum nucleon--nucleon separation $\dmin=0.5$~fm.}
  \label{fig:pair}
\end{figure*}

Starting from the intrinsic $A$-body wave function $\Psi_0(\rv_1,\dots,\rv_A)$ of the nuclear ground state $\lvert\Psi_0\rangle$, in which the nucleon positions satisfy the centre-of-mass constraint $\sum_{i=1}^{A}\rv_i=0$,
integrating the probability density $\lvert\Psi_0\rvert^2$ over the coordinates of the remaining nucleons yields the one-body density $\pone(\rv_1)$ and the two-body density $\ptwo(\rv_1,\rv_2)$, both normalised to unity.
From there, one obtains the connected two-body correlation function $\Ccorr(\rv_1,\rv_2)\equiv\ptwo(\rv_1,\rv_2)-\pone(\rv_1)\,\pone(\rv_2)$.

Quantum fluctuations of the nuclear size are characterised by the intrinsic isoscalar monopole ($\ell=0$) operator $\Qzero\equiv\sum_{i=1}^{A}r_i^2$.
Divided by the mass number, it gives the mean-square radius of a single configuration, $\Rm^2\equiv\Qzero/A$.
The magnitude of these fluctuations is given by the variance of $\Qzero$ in the ground state, $\Var(\Qzero)\equiv\gsavg{\Qzero^2}-\gsavg{\Qzero}^2$, where $\gsavg{\,\cdot\,}$ denotes a ground-state expectation value.
By completeness of the eigenstates $\lvert\nu\rangle$ of the nuclear Hamiltonian, this variance
coincides with the non-energy-weighted isoscalar monopole sum rule of low-energy nuclear structure~\cite{Bonaiti:2025euf,Porro:2024pdn,Blaizot:2026ipf},
\begin{equation}
  \Var(\Qzero)=\sum_{\nu\neq0}\big\lvert\langle\nu\rvert\Qzero\lvert\Psi_0\rangle\big\rvert^2\equiv\mzero .
  \label{eq:Q0}
\end{equation}

Expanding $\Qzero^2=\sum_ir_i^4+\sum_{i\neq j}r_i^2r_j^2$, taking the ground-state expectation value, and subtracting $\gsavg{\Qzero}^2$ splits the variance of the nuclear size into a one-body term and a two-body correlation term~\cite{Blaizot:2026ipf},
\begin{equation}
  \Var(\Qzero)=A\,\Varone(r^2)+A(A-1)\,\Cov(r_1^2,r_2^2) ,
  \label{eq:split}
\end{equation}
where the one-body variance $\Varone(r^2)\equiv\gsavg{r^4}-\gsavg{r^2}^2$ is entirely determined by the radial density profile $\pone(r_1)$,
while the covariance $\Cov(r_1^2,r_2^2)\equiv\gsavg{r_1^2r_2^2}-\gsavg{r^2}^2$ carries the radial correlations between pairs of nucleons.
It can be written as an integral over $\Ccorr(\rv_1,\rv_2)$.
For a rotationally invariant ground state, such as the $J^\pi=0^+$ ground state of \Osixteen{}, the one-body density is spherically symmetric, $\pone(\rv)=\pone(r)$, and integrating over the solid angles of the two nucleons gives
\begin{equation}
  \begin{aligned}
  \Cov(r_1^2,r_2^2)&=\iint {\rm d}^3r_1\,{\rm d}^3r_2\;r_1^2r_2^2\,\Ccorr(\rv_1,\rv_2)\\
  &=(4\pi)^2\iint {\rm d}r_1\,{\rm d}r_2\;r_1^4r_2^4\\
  &\qquad\times\pone(r_1)\,\pone(r_2)\,\hzero(r_1,r_2).
  \end{aligned}
  \label{eq:cov}
\end{equation}
Here $\hzero(r_1,r_2)$ is the $\ell=0$ component, i.e.\ the average over the directions of the two nucleons, of the pair correlation function $h(\rv_1,\rv_2)\equiv\ptwo(\rv_1,\rv_2)/[\pone(\rv_1)\,\pone(\rv_2)]-1$.
$\hzero>0$ means that a pair of nucleons is found at radii $r_1$ and $r_2$ more often than in the absence of correlations.
Since the integrand includes a factor $r_1^4r_2^4$, which arises from the operator $r_1^2r_2^2$ and from the volume elements, larger radii carry greater weight in the integral,
and $\Cov(r_1^2,r_2^2)$ mainly reflects two-body radial correlations at the surface and in the outer region of the nucleus, rather than in its interior.

\begin{figure}[t]
  \centering
  \includegraphics[width=\linewidth]{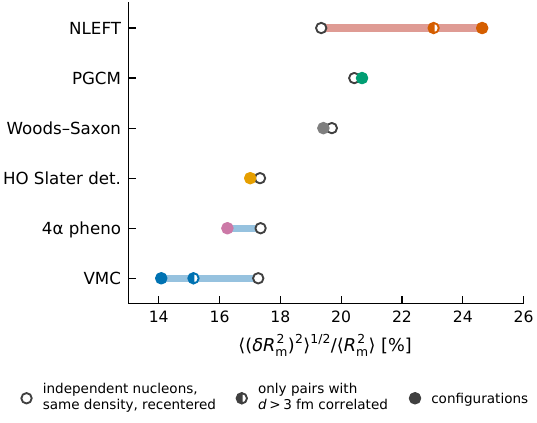}
  \caption{Relative standard deviation of the mean-square radius $\Rm^2$ of the \Osixteen{} configurations (filled symbols) and of the benchmark of independent nucleons with the same one-body density (open symbols); the difference in quadrature between the two gives the normalised excess two-body radial contribution. In addition to the four ensembles used in the collisions, a harmonic-oscillator Slater determinant (HO Slater det.) and a phenomenological four-$\alpha$ model ($4\alpha$~pheno) are shown. The filled-symbol ensembles have a minimum nucleon--nucleon separation $\dmin$ of at least $0.5$~fm ($0.9$~fm for the four-$\alpha$ model). The half-filled symbols for NLEFT and VMC keep only the excess two-body covariance from pairs with separation $d>3$~fm (about $63\%$ of the pairs). Statistical uncertainties are smaller than the symbols.}
  \label{fig:size}
\end{figure}

Figure~\ref{fig:pair} shows the $\ell=0$ pair correlation function $\hzero(r_1,r_2)$ of Eq.~\eqref{eq:cov} for the four ensembles.
Since recentering by itself correlates independent nucleons,
the quantity displayed is $\hzero-\hzeronull$, where $\hzeronull$ is evaluated for an independent-nucleon benchmark: nucleons drawn independently, recentered in the same way, with the same one-body density, and without minimum inter-nucleon distance.
In the NLEFT ensemble, two nucleons are found simultaneously at large radii ($r_1,r_2\gtrsim3$~fm) more often than in the benchmark, by more than $20\%$ at the largest radii,
while pairs with one nucleon near the centre and the other at the surface are depleted.
Thus, when one nucleon lies far from the centre, the others tend to do so as well, and the nucleus as a whole is larger in some configurations and smaller in others.
The VMC ensemble shows the opposite pattern, in addition to the expected short-range repulsive hole near the centre:
pairs with both nucleons at the surface are depleted by a comparable amount and inner--outer pairs are enhanced,
so that the outward displacement of one nucleon tends to be compensated by the others.
For PGCM, as expected from its sampling from a fixed average distribution, and for the WS reference, the difference is compatible with zero over most of the plane.

The impact on the overall nuclear size is quantified in Fig.~\ref{fig:size}, which compares the relative standard deviation of $\Rm^2=\Qzero/A$ in each ensemble with that of the associated independent-nucleon benchmark.
Compared to the latter, the relative fluctuation is enhanced by $(27\pm1)\%$ for NLEFT and reduced by $(18\pm1)\%$ for VMC,
whereas PGCM and WS agree with their benchmarks within $2\%$.
Two extra reference \Osixteen{} structures put this contrast into perspective:
Within a harmonic-oscillator Slater determinant (see \ref{app:cm}), which includes antisymmetrisation only, and a phenomenological four-$\alpha$ model~\cite{Rybczynski:2017nrx,Bozek:2019wyr}, the fluctuation is reduced by only $2\%$ and $6\%$, respectively.

Unlike the short-range repulsion between nucleons, which acts at separations of about $1$~fm~\cite{Broniowski:2010jd}, these correlations extend over the whole nucleus: they are thus long-range in the sense of Ref.~\cite{Blaizot:2026ipf}.
When the excess variance is split additively according to the pair separation $d=\lvert\rv_1-\rv_2\rvert$,
pairs with $d>3$~fm (a separation larger than the rms radius of \Osixteen{}, taken here as the operational definition of long range)
still carry about two thirds of the effect for both NLEFT and VMC (half-filled symbols in Fig.~\ref{fig:size}).
Conversely, a $1$~fm hard core imposed on independent nucleons drawn from the VMC one-body density, at the same rms radius, reproduces less than half of the VMC reduction ($-7\%$ against $-18\%$)
and none of its $d>3$~fm part, nor the surface depletion of Fig.~\ref{fig:pair}(b).
In contrast to angular eccentricity ratios such as $\varepsilon_2\{4\}/\varepsilon_2\{2\}$, for which such a hard core already reproduces the VMC result~\cite{Zhang:2024vkh},
the excess size fluctuations of the NLEFT and VMC ensembles are thus carried mainly by long-range radial correlations.

To quantify these radial correlations by a single dimensionless number, we follow the two-body framework developed for angular correlations~\cite{Giacalone:2023hwk,Duguet:2025hwi,Blaizot:2025bfu,Bofos:2026huw},
in which the strength of the $n$th azimuthal harmonic is measured by~\cite{Blaizot:2025bfu}
\begin{equation}
  \begin{aligned}
  \Bsig_n^2&=\frac{2\pi}{3}\,\frac{\langle\Ehat_n\rangle}{\langle\Rhat_n\rangle^2}\quad(n\geq2) ,\\
  \Ehat_n(\rv_1,\rv_2)&=r_{1\perp}^n\,r_{2\perp}^n\,{\rm e}^{{\rm i}n(\phi_1-\phi_2)}.
  \end{aligned}
  \label{eq:Bn}
\end{equation}
In the definition of $\Bsig_n^2$, $\langle\Ehat_n\rangle$ is an average over pairs of nucleons, $\langle\Rhat_n\rangle=\gsavg{\rperp^n}$ a single-nucleon average,
and the prefactor is fixed by requiring $\Bsig_2=\beta_2$ for a rigid axially symmetric rotor.
Equation~\eqref{eq:Bn} has no direct $n=0$ analogue: the weight $\rperp^0$ is trivial, and for the lowest non-trivial radial weight, $r^2$,
the disconnected term $\pone\pone$ no longer integrates to zero, so that the connected correlation, i.e., the covariance $\Cov(r_1^2,r_2^2)$, must be used.
The radial (monopole) correlation strength is therefore defined as
\begin{equation}
  \begin{array}{c}
  \Bzero^2\equiv\dfrac{\Cov(r_1^2,r_2^2)}{4\,\gsavg{r^2}^2}
  =\dfrac{A}{A-1}\dfrac{\Var(\Qzero)-A\,\Varone(r^2)}{4\,\gsavg{\Qzero}^2} ,\\[3.5mm]
  \dfrac{\Var(\Rm^2)}{\gsavg{\Rm^2}^2}=\dfrac1A\left(\dfrac{\gsavg{r^4}}{\gsavg{r^2}^2}-1\right)+4\left(1-\dfrac1A\right)\Bzero^2 .
  \label{eq:B0}
\end{array}
\end{equation}
The factor $1/4$ plays the role of $2\pi/3$ in Eq.~\eqref{eq:Bn} and ensures $\Bzero=\sigma_\lambda$ for a global scaling (breathing) mode
$\rv_i\to\lambda\rv_i$ with $\langle\lambda\rangle=1$ and a small variance $\Var(\lambda)=\sigma_\lambda^2$.
Since $\Cov(r_1^2,r_2^2)$ can have either sign, the signed square root $\Bzero\equiv\operatorname{sgn}(\Bzero^2)\,\lvert\Bzero^2\rvert^{1/2}$ is quoted, as in Ref.~\cite{Blaizot:2025bfu}.
The second line of Eq.~\eqref{eq:B0} shows that the one-body term is suppressed by $1/A$.
Even in a light nucleus such as \Osixteen{}, the two-body term reaches the size of the one-body term for $\lvert\Bzero\rvert\approx0.1$.

High-energy collisions probe the nucleus projection on the plane perpendicular to the beam axis, through the transverse size operator $\Qperp$,
which mixes $\Qzero$ with the quadrupole operator $\Qtwozero\equiv\sum_ir_i^2\,Y_{20}(\hat{\rv}_i)$~\cite{Blaizot:2026ipf}.
Defining $\Bzeroperp$ in the same way (the factor $1/4$ is unchanged, since $\rperp^2$ also scales as $\lambda^2$) and averaging over orientations, one obtains
\begin{equation}
  \begin{array}{c}
  \displaystyle\Qperp\equiv\sum_{i=1}^{A}r_{i\perp}^2=\frac23\left(\Qzero-\sqrt{\frac{4\pi}{5}}\,\Qtwozero\right) ,\\[5mm]
  \Bzeroperp^2\equiv\dfrac{\Cov(r_{1\perp}^2,r_{2\perp}^2)}{4\,\gsavg{\rperp^2}^2}
  =\Bzero^2+\dfrac{1}{20}\dfrac{\gsavg{r_1^2r_2^2\,P_2(\hat{\rv}_1\cdot\hat{\rv}_2)}}{\gsavg{r^2}^2} .
  \end{array}
  \label{eq:leak}
\end{equation}
The second term describes how three-dimensional quadrupole ($\ell=2$) two-body correlations affect the transverse radial channel through the average over random orientation.
Earlier studies of size and mean-$p_T$ fluctuations as probes of nuclear structure concentrated mainly on this contribution, through the quadrupole deformation~\cite{Giacalone:2019pca,Jia:2021qyu,Giacalone:2023hwk,STAR:2024wgy,Mehrabpour:2026yuc};
Eq.~\eqref{eq:leak} separates it from the radial correlation $\Bzero^2$.

The results are collected in Table~\ref{tab:B0}.
NLEFT and VMC have radial strengths of opposite sign, $\Bzero=+0.082$ and $-0.049$,
and for both the $\ell=2$ term has the same sign as $\Bzero^2$ but contributes only about $15\%$ and $25\%$ of $\Bzeroperp^2$.
For these two ensembles, the two-body part of the transverse size fluctuations comes mainly from the three-dimensional radial correlations and not from the projected $\ell=2$ term.

The PGCM configurations used here carry strong angular correlations from their four-$\alpha$ cluster arrangement;
yet their $\Bzero$, like that of the WS reference, mainly reflects the kinematic effect of the centre-of-mass constraint rather than a dynamical radial correlation,
since the constraint $\sum_i\rv_i=0$ alone gives independent nucleons $\Bzero\simeq+0.02$--$0.03$ for $A=16$
(the WS value is slightly lowered by the rejection of whole configurations when one pair is separated by less than $\dmin=0.5$~fm).
This illustrates the lack of sensitivity of $\Bzero$ to static deformation and, for the PGCM ensemble considered here, to angular clustering.
Unlike the angular harmonics, whose recentering bias can be removed by a random global translation~\cite{Blaizot:2025bfu}, the intrinsic operator $\Qzero$ is translation invariant,
and Eqs.~\eqref{eq:B0} and~\eqref{eq:leak} are kept without subtraction of this offset.
Recentering only shifts the reference origin to the centre of mass without changing the relative geometry of the nucleons;
in collisions, a global shift of the \Osixteen{} nucleus is absorbed into the uniformly sampled impact parameter and does not affect the collision observables.
Checks at the nucleon and collision levels are given in \ref{app:cm}.

\begin{table}[t]
  \centering
  \setlength{\tabcolsep}{4.5pt}
  \begin{tabular}{lccc}
    \hline
    Ensemble & $\Bzero$ & $\ell=2$ term ($10^{-3}$) & $\Bzeroperp$ \\
    \hline
    NLEFT & $+0.082(1)$ & $+1.23(5)$ & $+0.089(1)$ \\
    VMC   & $-0.049(1)$ & $-0.79(3)$ & $-0.056(1)$ \\
    PGCM  & $+0.031(2)$ & $+0.05(2)$ & $+0.031(2)$ \\
    WS    & $+0.016(3)$ & $+0.28(2)$ & $+0.023(2)$ \\
    \hline
  \end{tabular}
  \caption{Strength of the two-body radial correlations in the four \Osixteen{} ensembles: $\Bzero$ and $\Bzeroperp$ of Eqs.~\eqref{eq:B0} and~\eqref{eq:leak}, quoted as signed square roots, and the $\ell=2$ term of Eq.~\eqref{eq:leak}, in units of $10^{-3}$, which adds to $\Bzero^2$ to give $\Bzeroperp^2$. Uncertainties are statistical, from a bootstrap over the configurations. The kinematic offset induced by the centre-of-mass constraint is quantified in \ref{app:cm}.}
  \label{tab:B0}
\end{table}

\section{From nuclear size fluctuations to mean-$p_T$ fluctuations}

To connect the size fluctuations of the nuclear ground state to the initial state of a high-energy collision, the transverse size of the fireball in each event is characterised by the mean-square radius of the initial energy density $e(\boldsymbol x)$,
integrated over the space-time rapidity window $2.4<\eta_s<3.5$,
\begin{equation}
  \Rperp^2\equiv\frac{\int {\rm d}^2\boldsymbol{x}\,\lvert\boldsymbol x\rvert^2\,e(\boldsymbol x)}{\int {\rm d}^2\boldsymbol{x}\,e(\boldsymbol x)}
  -\left\lvert\frac{\int {\rm d}^2\boldsymbol{x}\,\boldsymbol x\,e(\boldsymbol x)}{\int {\rm d}^2\boldsymbol{x}\,e(\boldsymbol x)}\right\rvert^2 .
  \label{eq:Rperp}
\end{equation}
As a first approximation, in central Pb+O collisions the heavy $^{208}$Pb nucleus acts as a smooth background,
and the deposited transverse energy density directly imprints the thickness function~\cite{Duguet:2025hwi} of the single light nucleus, $e(\boldsymbol x)\propto\sum_{i=1}^{A}g(\boldsymbol x-\rv_{i\perp})$,
where $g$ is a normalised isotropic nucleon profile with $\int {\rm d}^2\boldsymbol{x}\,\boldsymbol x\,g(\boldsymbol x)=0$ and $\int {\rm d}^2\boldsymbol{x}\,\lvert\boldsymbol x\rvert^2\,g(\boldsymbol x)=2\wnuc^2$.
Inserting this form into Eq.~\eqref{eq:Rperp} and shifting $\boldsymbol x\to\boldsymbol x+\rv_{i\perp}$ in each term, with $\sum_{i=1}^{A}\rv_{i\perp}=0$ in intrinsic coordinates, gives
\begin{equation}
  \begin{aligned}
  \Rperp^2&=\frac{\Qperp}{A}+2\wnuc^2 ,\\
  \frac{\evavg{(\delta\Rperp^2)^2}}{\evavg{\Rperp^2}^2}
  &=\left(\frac{\gsavg{\rperp^2}}{\gsavg{\rperp^2}+2\wnuc^2}\right)^{\!2}\frac{\Var(\Qperp)}{\gsavg{\Qperp}^2} .
  \end{aligned}
  \label{eq:transparent}
\end{equation}
Here $\evavg{\,\cdot\,}$ denotes an average over events, $\delta X\equiv X-\evavg{X}$, and $\Var(\Qperp)/\gsavg{\Qperp}^2=\frac{1}{A}\big(\gsavg{\rperp^4}/\gsavg{\rperp^2}^2-1\big)+4\big(1-\frac{1}{A}\big)\Bzeroperp^2$ is the transverse counterpart of Eq.~\eqref{eq:B0},
built from a one-body profile term and the two-body transverse radial correlation strength $\Bzeroperp^2$.

In the final state, the fluctuations of the initial transverse size are probed through the two-particle transverse-momentum correlation $\ktwo$ of charged particles~\cite{Broniowski:2009fm,Bozek:2012fw,ALICE:2014gvd,ATLAS:2024jvf},
\begin{equation}
  \ktwo\equiv\frac{\dptdpt}{\meanpt^2},
  \label{eq:k2}
\end{equation}
with $\meanpt\equiv{\evavg{\sum_ip_{T,i}}/\evavg{\Nch}}$ and
\begin{equation}
  \dptdpt\equiv\frac{\big\langle\sum_{i\neq j}\!\big(p_{T,i}-\meanpt\big)\big(p_{T,j}-\meanpt\big)\big\rangle}{\evavg{\Nch(\Nch-1)}} .
  \label{eq:dptdpt}
\end{equation}
$\ktwo$ is not exactly the relative variance $\evavg{(\delta[p_T])^2}/\evavg{[p_T]}^2$ of the fluctuations of the event-by-event mean transverse momentum $[p_T]$, but when the charged multiplicity does not vary much, it coincides with it while removing self-correlations.
Within a narrow centrality class, a more compact initial fireball ($\delta\Rperp^2<0$) has a higher energy density and larger transverse pressure gradients,
which drive a stronger radial flow and a higher $[p_T]$~\cite{Broniowski:2009fm,Bozek:2012fw,Blaizot:2026ipf}:
\begin{equation}
  \frac{\delta[p_T]}{\evavg{[p_T]}}\simeq -\kappaR\,\frac{\delta\Rperp^2}{\evavg{\Rperp^2}}
  \ \Longrightarrow\
  \sqrt{\ktwo}\approx\kappaR\,\frac{\evavg{(\delta\Rperp^2)^2}^{1/2}}{\evavg{\Rperp^2}} ,
  \label{eq:response}
\end{equation}
with $\kappaR>0$ a linear-response coefficient.
The two-body radial correlations in the \Osixteen{} ground state are thereby mapped, through the fluctuations of the initial transverse size, onto the final-state mean-$p_T$ fluctuation $\sqrt{\ktwo}$.

\begin{figure*}[t]
  \centering
  \includegraphics[width=\textwidth]{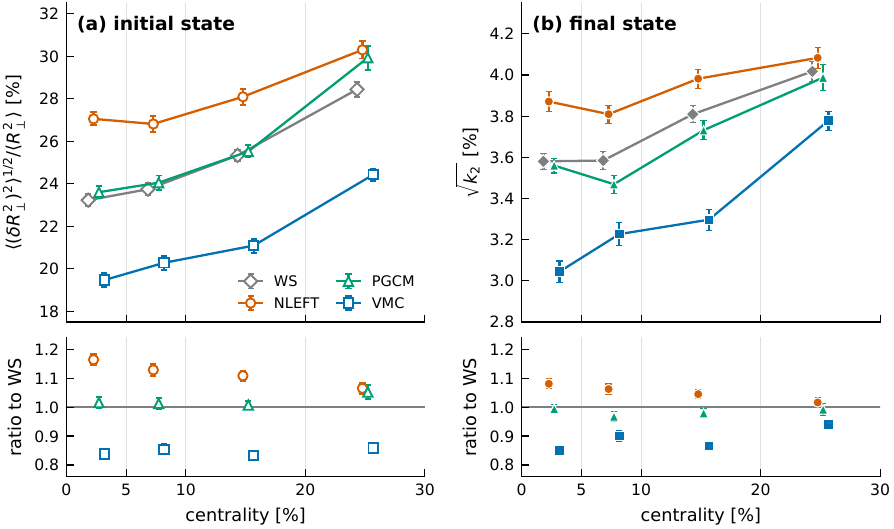}
  \caption{Variation with the four \Osixteen{} ensembles of the centrality dependence of observables in Pb+O collisions at $\snn=70.9$~GeV.
  (a)~Initial state: relative standard deviation of $\Rperp^2$, $\langle(\delta\Rperp^2)^2\rangle^{1/2}/\langle\Rperp^2\rangle$, where $\Rperp$ is the rms transverse radius of the initial energy density
  in the spatial rapidity window $2.4<\eta_s<3.5$ in the laboratory frame (open symbols).
  (b)~Final state: $\sqrt{\ktwo}$ of charged particles with $0.2<p_T<3.0$~GeV, $|\boldsymbol{p}|>2$~GeV and $2.4<\eta<3.5$,
  evaluated from all pairs of these particles (full symbols).
  The lower panels show the ratio to the Woods--Saxon (WS) result.
  All panels are obtained from the same dynamical events and the same centrality classes,
  defined by the total energy of all final-state particles with $2.0<\eta<4.5$.
  Error bars are statistical. Points are shifted horizontally for visibility.}
  \label{fig:k2}
\end{figure*}

To test this effect in a realistic dynamical evolution, a hybrid model chain is used to simulate fixed-target Pb+O collisions at $\snn=70.9$~GeV, which corresponds to a rapidity shift of $4.325$ to the laboratory frame.
The initial state is generated with the $(3+1)$D saturation model McDIPPER~\cite{Garcia-Montero:2023gex}, which includes sub-nucleonic hotspots and thickness fluctuations~\cite{Garcia-Montero:2025bpn,Krupczak:2026byr}, with a gluon normalisation factor $K_g=1.42$.
The $^{208}$Pb nucleus is described as a collection of nucleons following a spherical Woods--Saxon distribution, and \Osixteen{} by each of the four ensembles of Sec.~\ref{sec:structure} (for VMC the original table is used, which leaves the one-body radial moments and $\Bzero$ unchanged).
The system then evolves with the $(3+1)$D viscous relativistic hydrodynamics code CLVisc~\cite{Pang:2018zzo,Wu:2021fjf}, with the NEOS-BQS equation of state~\cite{Monnai:2019hkn} and a constant specific shear viscosity of $0.12$.
After Cooper--Frye particlisation, each hydrodynamic event is oversampled $200$ times and passed to the hadronic transport model SMASH~\cite{SMASH:2016zqf} for hadronic rescattering and decays.
The overall normalisation is calibrated on the charged-particle multiplicity in the most central Au+Au collisions at $\snn=62.4$~GeV~\cite{PhysRevC.83.024913,PhysRevC.93.024901},
and the same model setup gives a fair description of the shape of the calorimeter energy spectrum and of the anisotropic flow
measured by LHCb in fixed-target Pb+Ne and Pb+Ar collisions at $70.9$~GeV~\cite{LHCb:2025ixz}. The calibration and validation are detailed in \ref{app:validation}.

Following the LHCb practice of defining centrality in fixed-target collisions through the total calorimeter energy~\cite{LHCb:2025ixz,LHCb:2021ysy},
the events of each ensemble are divided into the $0$--$5\%$, $5$--$10\%$, $10$--$20\%$ and $20$--$30\%$ classes according to the percentiles of the total energy of all final-state particles, charged and neutral, in the laboratory window $2.0<\eta<4.5$;
the initial size fluctuations and the final-state $\sqrt{\ktwo}$ are evaluated on the same hydrodynamic events and in the same centrality classes.
$\sqrt{\ktwo}$ is obtained from Eqs.~\eqref{eq:k2} and~\eqref{eq:dptdpt} for charged particles with $2.4<\eta<3.5$, $0.2<p_T<3.0$~GeV and $|\boldsymbol{p}|>2$~GeV, pairing all particles of the $200$ oversamples of each hydrodynamic event;
a centrality bin-width correction is applied in each centrality class.
Each centrality class contains about $2200$--$4000$ hydrodynamic events, and the statistical uncertainties are obtained from a bootstrap over events.
Ratios quoted for the $0$--$20\%$ range are inverse-variance weighted averages over the three most central classes.

\section{Simulation results}

Figure~\ref{fig:k2} shows the results.
In the 0--20\% most central collisions, the relative standard deviation of $\Rperp^2$ in the initial state (left panels) is ordered as NLEFT $>$ WS $\approx$ PGCM $>$ VMC, reproducing the trend observed in Fig.~\ref{fig:size}.
The NLEFT value is 13\% larger than the WS value, while the VMC results are 16\% smaller,
with PGCM being compatible with WS within uncertainties.
This is the ordering expected from the two-body radial correlations of the nucleus (Table~\ref{tab:B0}),
which enhance the size fluctuations for NLEFT and suppress them for VMC.
This ordering persists in the final state (right panels):
$\sqrt{\ktwo}$ is 6\% above the WS value for NLEFT and 13\% below it for VMC,
and PGCM remains close to WS.
The differences are somewhat smaller than in the initial state:
In the 0--20\% range, NLEFT and VMC differ by $(35\pm2)\%$ in the initial size fluctuations
and by $(21.6\pm1.4)\%$ in $\sqrt{\ktwo}$.
In the 20--30\% class the separation is reduced: for NLEFT and PGCM, $\sqrt{\ktwo}$ is compatible with the WS value within uncertainties,
while for VMC it remains $(6\pm2)\%$ below.
A difference of about $20\%$ in central collisions shows that mean-$p_T$ fluctuations in collisions with light nuclear targets
are sensitive to the size fluctuations of the target ground state.

Comparing Fig.~\ref{fig:k2} with the nuclear-structure analysis of Sec.~\ref{sec:structure} (Fig.~\ref{fig:size} and Table~\ref{tab:B0}) makes the correspondence between the final-state signal and the two-body radial correlations explicit.
Although the PGCM configurations used here carry angular four-$\alpha$ cluster correlations, their initial size fluctuations and their final-state $\sqrt{\ktwo}$ are indistinguishable within uncertainties from the WS reference in the 0--20\% centrality range.
In these simulations, mean-$p_T$ fluctuations show no sensitivity to the angular clustering of the PGCM configurations and follow the monopole fluctuations of the nuclear size.
The independent-nucleon benchmarks of Fig.~\ref{fig:size} show, in addition, that the NLEFT benchmark is close to WS,
so that the enhancement of NLEFT relative to WS in Fig.~\ref{fig:k2} originates almost entirely from its positive two-body radial correlation;
the suppression of VMC relative to WS, by contrast, reflects both a one-body radial profile with a smaller $\gsavg{r^4}/\gsavg{r^2}^2$ and a negative two-body radial correlation.
The opposite signs of the two \abinitio{} approaches in the two-body radial channel thus provide the main contribution to the difference of about $20\%$ in the final state.

The relative differences among the ensembles are smaller in the final state than in the initial state, as expected,
because additional fluctuations during the initial stage and the dynamical evolution, unrelated to the overall transverse size, also contribute to $\ktwo$~\cite{ATLAS:2024jvf},
which moderately dilutes the contrast set by the size fluctuations alone.
With the separation in the $20$--$30\%$ class reduced by more than half,
the most central collisions ($0$--$20\%$) are the most favourable window to probe this effect.

\section{Summary and outlook}

In this work the fluctuation of the size of the \Osixteen{} ground state has been split into a part determined by the one-body density and a two-body part;
the latter is the monopole ($\ell=0$) member of the spectrum of two-body correlations and is quantified by a dimensionless strength $\Bzero$.
In this channel the NLEFT and VMC configurations have opposite signs.
Relative to the independent-nucleon benchmark with the same one-body density, the relative standard deviation of the mean-square radius is $27\%$ larger and $18\%$ smaller, respectively.
These correlations extend over the whole nucleus, and neither the short-range repulsion nor the cluster references considered here produce them.
In hybrid McDIPPER + CLVisc + SMASH simulations of fixed-target Pb+O collisions at $\snn=70.9$~GeV, the difference survives to the final state:
in the 0--20\% centrality range the $\sqrt{\ktwo}$ ratio quantifying mean-$p_T$ fluctuations differs by about $20\%$ between the two sets of configurations,
whereas the PGCM configurations used here, which carry angular cluster correlations, are indistinguishable from the WS reference within uncertainties.

Here these differences between nuclear-structure models were obtained within a single dynamical-model setup, but should be robust over model changes, at least at the qualitative level.
On the other hand, it is clear to us that investigating only mean-$p_T$ fluctuations in the single Pb+O system may not allow one to distinguish experimentally between the different nuclear-structure models.
However, combining them with measurements of multiplicity and anisotropic flow, which can be used to constrain the medium response and the fluctuations unrelated to nuclear structure~\cite{LHCb:2025ixz,Giacalone:2024ixe,Lu:2025cni}, will be a step into that direction when data are available.
Another possibility is to use other systems, as e.g.\ Pb+Ne or Pb+Ar collisions.
However, one should note that for deformed targets, the $\ell=2$ term of Eq.~\eqref{eq:leak} also contributes to the transverse size fluctuations and has to be separated from the monopole term.

In global analyses that constrain nuclear structure with light-ion collision data, incorporating the long-range $\ell=0$ radial channel alongside angular correlations will be essential for a complete characterisation of the nuclear ground state.
Finally, $\Var(\Qzero)$ is the monopole sum rule $\mzero$ [Eq.~\eqref{eq:Q0}], which sums over all monopole excitations,
whereas the monopole strength is measured over finite ranges of excitation energy~\cite{Bonaiti:2025euf}.
Calculations of the monopole strength and of its sum rules~\cite{Yamada:2011ri,Porro:2024pdn,Bonaiti:2025euf} therefore provide a test that is independent of collisions,
while mean-$p_T$ fluctuations provide, in principle, information from the high-energy side that is complementary to low-energy spectroscopy.

\section*{Acknowledgments}
X.\ F.\ thanks Ze-Fang Jiang and Jie Zhu for discussions, and Giuliano Giacalone for helpful comments and discussions.
We are grateful to Ulf-G. Mei{\ss}ner, Dean Lee and Shihang Shen for providing the NLEFT configurations.
The authors acknowledge support by the Deutsche Forschungsgemeinschaft (DFG, German Research Foundation) through the CRC-TR 211 ‘Strong-interaction matter under extreme conditions’ – project number 315477589 – TRR 211.
X.\ F.\ is also supported in part by the China Scholarship Council (CSC) under Grant No.\ 202506770095.
Computations for this work were performed on the GPU cluster of the University of Bielefeld, supported by HPC.NRW.

\appendix
\setcounter{figure}{0}
\renewcommand{\theHfigure}{app\Alph{section}.\arabic{figure}}
\setcounter{table}{0}
\renewcommand{\theHtable}{app\Alph{section}.\arabic{table}}

\section{\texorpdfstring{\raggedright Centre-of-mass constraint and harmonic-oscillator reference}{Centre-of-mass constraint and harmonic-oscillator reference}}
\label{app:cm}

\textbf{Nucleon level.}
Equations~\eqref{eq:B0} and~\eqref{eq:leak} are defined in intrinsic coordinates, in which the nucleon positions satisfy $\sum_i\rv_i=0$.
This constraint alone induces a two-body covariance of order $1/A^2$ (giving $\Bzero\sim 1/A$) between the nucleons, so that $\Bzero$ does not vanish even for independent nucleons.
For $A$ nucleons drawn independently at positions $\rv_i^{\rm lab}$ from a spherically symmetric density with radial moments $\mu_k^{\rm lab}\equiv\langle\lvert\rv^{\rm lab}\rvert^k\rangle$
and then recentered, $\rv_i=\rv_i^{\rm lab}-\frac1A\sum_j\rv_j^{\rm lab}$, the variance of $\Qzero$ is exactly
\begin{equation}
  \begin{aligned}
  \Var(\Qzero)&=A\left(1-\frac1A\right)^{\!2}\left[\mu_4^{\rm lab}-\big(\mu_2^{\rm lab}\big)^2\right]\\
  &\quad+\frac23\left(1-\frac1A\right)\big(\mu_2^{\rm lab}\big)^2 .
  \end{aligned}
  \label{eq:cmexact}
\end{equation}
In the Gaussian limit, $\Var(\Qzero)$ exceeds $A\,\Varone(r^2)$ by the factor $A/(A-1)$ and $\Bzero^2=1/[6\,(A-1)^2]$, which gives $\Bzero=+0.027$ for $A=16$.
Table~\ref{tab:cm} shows the same quantities for the three-parameter Fermi density of the WS reference.
Direct sampling of independent nucleons agrees with Eq.~\eqref{eq:cmexact},
and the WS configurations used in the simulations lie below both, because whole configurations that contain a pair of nucleons closer than $\dmin=0.5$~fm are rejected when they are generated.
The open-symbol WS benchmark of Fig.~\ref{fig:size} uses the same recentered independent-nucleon moment construction (close to the first two rows of Table~\ref{tab:cm}),
so that the slightly smaller filled WS symbol reflects only the reduction caused by this rejection.
For the correlated NLEFT and VMC many-body ensembles, the kinematic term cannot be subtracted uniquely with Eq.~\eqref{eq:cmexact}.
Estimated with independent nucleons of the same one-body density, it amounts to about one tenth of $\lvert\Bzero^2\rvert$ for both NLEFT and VMC and does not change the conclusions.

\begin{table}[t]
	\centering
	\setlength{\tabcolsep}{3pt}
	\begin{tabular}{lccc}
		\hline
		WS ensemble & $\dfrac{\Var(\Qzero)}{A\,\Varone(r^2)}-1$ & $\Bzero^2$ ($10^{-3}$) & $\Bzero$ \\[1.5ex]
		\hline
		Indep., exact & $+5.74\%$ & $0.565$ & $+0.024$ \\
		Indep., sampled & $+5.70(4)\%$ & $0.560(3)$ & $+0.024$ \\
		Simulation table & $+2.8(1.0)\%$ & $0.27(10)$ & $+0.016(3)$ \\
		\hline
	\end{tabular}
	\caption{Effect of the centre-of-mass constraint for the three-parameter Fermi density of the WS reference ($A=16$): excess of $\Var(\Qzero)$ over the one-body term, and the corresponding $\Bzero^2$ and $\Bzero$.
		First row: recentered independent nucleons, from the exact moments of Eq.~\eqref{eq:cmexact}.
		Second row: the same, from $1.6\times10^{7}$ sampled configurations without a minimum separation.
		Third row: value for the WS configurations used in the simulations.}
	\label{tab:cm}
\end{table}

\textbf{Collision level.}
Without recentering, an \Osixteen{} configuration is only displaced as a whole relative to the origin of the coordinates, and the relative geometry of its nucleons is unchanged.
With the sampling weight of the impact-parameter value $b$ proportional to $b\,{\rm d}b$ and the definition of centrality by percentiles of the final-state energy, the ensembles with and without recentering are equivalent.
This is tested with two sets of WS simulations, recentered (about $2800$ hydrodynamic events per centrality class) and not recentered (about $1200$ per class),
which use the same McDIPPER + CLVisc + SMASH chain, kinematic windows and centrality definition as in the main text.
In the $0$--$20\%$ centrality range, the sample without recentering differs from the recentered one by $(+0.7\pm1.4)\%$ in the relative standard deviation of $\Rperp^2$ in the initial state
and by $(-0.7\pm1.5)\%$ in $\sqrt{\ktwo}$ in the final state; there is no difference within the uncertainties.

\textbf{Harmonic-oscillator reference.}
The harmonic-oscillator reference of Fig.~\ref{fig:size} is the single Slater determinant of the closed-shell $(0s)^4(0p)^{12}$ configuration of \Osixteen{} with oscillator length $b_{\rm ho}$, which contains antisymmetrisation only.
In the laboratory frame, with $Q_0^{\rm lab}\equiv\sum_i\lvert\rv_i^{\rm lab}\rvert^2$, it has $\langle Q_0^{\rm lab}\rangle=36\,b_{\rm ho}^2$ and $\Var(Q_0^{\rm lab})=36\,b_{\rm ho}^4$.
Since the centre of mass is in the $0s$ state and factorises from the intrinsic wave function, its contribution can be removed exactly,
and the relative standard deviation of the intrinsic $\Rm^2$ is $\sqrt{2/69}=17.03\%$,
which is $1.89\%$ below the benchmark of recentered independent nucleons with the same one-body density (the $2\%$ quoted in the main text).
The $20\,000$ configurations shown in Fig.~\ref{fig:size} are generated by exact sequential sampling of the projection determinantal point processes of the four independent spin--isospin components,
with $b_{\rm ho}=2.60~\mathrm{fm}/1.5\simeq1.73$~fm; they are then recentered, and nucleon pairs closer than $0.5$~fm are moved apart.
The sampled value, $(17.01\pm0.09)\%$, agrees with the analytic result, which has no minimum separation
(before the pairs are moved apart, only $0.25\%$ of them are closer than $0.5$~fm, so that this step has a negligible effect).

\section{Calibration and validation of the model chain}
\label{app:validation}
\begin{figure*}[t]
  \centering
  \includegraphics[width=\textwidth]{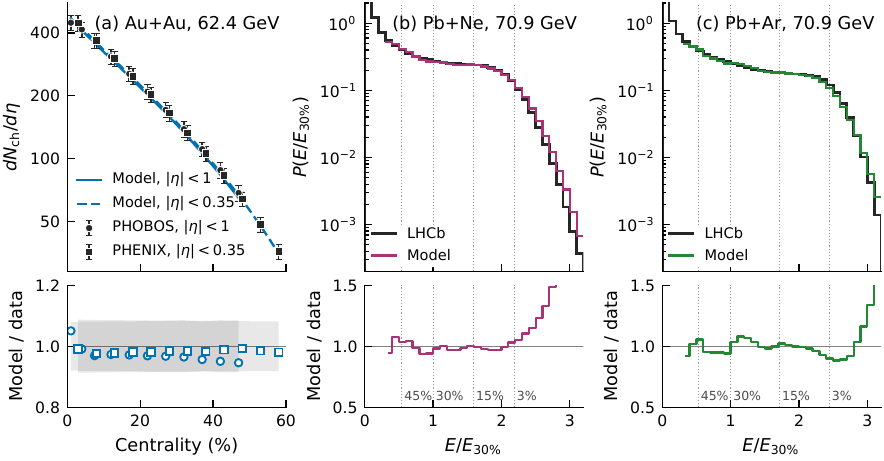}
  \caption{Calibration of the dynamical model and validation of the centrality determination.
  (a)~Charged-particle ${\rm d}\Nch/{\rm d}\eta$ as a function of centrality in Au+Au collisions at $\snn=62.4$~GeV:
  model (lines, evaluated in the matching $\lvert\eta\rvert$ window of each experiment) and data from PHOBOS ($\lvert\eta\rvert<1$, circles) and PHENIX ($\lvert\eta\rvert<0.35$, squares)~\cite{PhysRevC.83.024913,PhysRevC.93.024901}, with error bars showing the systematic uncertainties.
  The lower panel shows the ratio of model to data, with the same symbols; the grey bands are the systematic uncertainties of the data.
  (b),~(c)~Distribution of the total energy $E$ of all final-state particles in $2.0<\eta<4.5$ in fixed-target Pb+Ne and Pb+Ar collisions at $\snn=70.9$~GeV (coloured),
  compared with the calorimeter energy spectrum of LHCb~\cite{LHCb:2025ixz} (black); each spectrum is divided by its own energy at the $30\%$ centrality percentile, $E_{30\%}$, and the model is drawn only down to the $57\%$ percentile.
  The vertical dotted lines mark the LHCb class boundaries at $3\%$, $15\%$, $30\%$ and $45\%$.
  The lower panels show the ratio of model to data.}
  \label{fig:valcent}
\end{figure*}

\begin{figure*}[t]
  \centering
  \includegraphics[width=\textwidth]{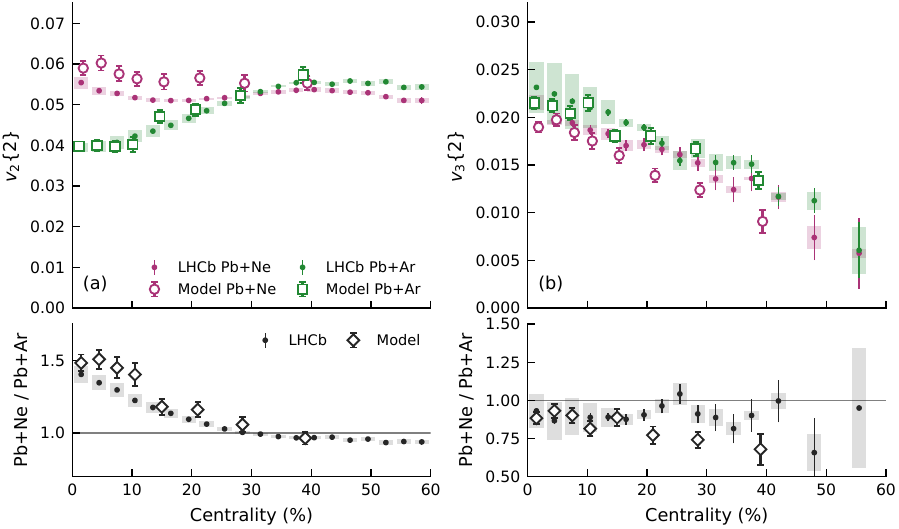}
  \caption{(a)~$v_2\{2\}$ and (b)~$v_3\{2\}$ of charged particles as a function of centrality in Pb+Ne and Pb+Ar collisions at $\snn=70.9$~GeV.
  Open symbols: model, with statistical error bars. Filled points: LHCb data~\cite{LHCb:2025ixz}, with statistical error bars and coloured bands for the systematic uncertainties.
  The lower panels show the ratio of Pb+Ne to Pb+Ar: open diamonds for the model, filled points and grey bands for LHCb.}
  \label{fig:valflow}
\end{figure*}
The main parameters of the hybrid dynamical model are given in the main text.
In McDIPPER each nucleon consists of three hotspots and the thickness carries log-normal fluctuations;
$^{208}$Pb follows a Woods--Saxon distribution with $R=6.62$~fm and $a=0.546$~fm~\cite{DeVries:1987-3pf,Loizides:2014vua}.
The hydrodynamic evolution starts at $\tau_0=0.6$~fm with zero initial transverse flow, uses a constant specific shear viscosity $\eta T/(e+P)=0.12$ and zero bulk viscosity, propagates the net-baryon current without diffusion, and switches to SMASH-3.1 at an energy density of $0.4$~GeV/fm$^3$.
The gluon normalisation factor $K_g$ in McDIPPER is fixed by the charged-particle yield per participant pair in the $0$--$3\%$ class of PHOBOS in Au+Au collisions at $\snn=62.4$~GeV;
the other centrality classes are results of the model.
Figure~\ref{fig:valcent}(a) compares ${\rm d}\Nch/{\rm d}\eta$ as a function of centrality with the data from PHOBOS ($\lvert\eta\rvert<1$) and PHENIX ($\lvert\eta\rvert<0.35$)~\cite{PhysRevC.83.024913,PhysRevC.93.024901}.
The model reproduces the centrality dependence of both PHOBOS and PHENIX within the experimental systematic uncertainties across all centrality classes.

The same parameters are used for fixed-target Pb+Ne and Pb+Ar collisions at $\snn=70.9$~GeV, with $1950$ hydrodynamic events for each system, covering the $0$--$60\%$ centrality range; the value $\eta T/(e+P)=0.12$ is chosen to match the flow scale in the most central collisions, while the centrality dependence, the Pb+Ne to Pb+Ar ratios, and the energy spectra are results of the model.
For $^{20}$Ne the NLEFT configurations are used~\cite{Giacalone:2024luz,Lu:2018bat,Elhatisari:2017eno};
the $^{40}$Ar configurations are taken from a public repository of nuclear configurations~\cite{WSNT:GlauberNucleusConfigs}, in which they are labelled as NLEFT.
Centrality is defined as for Pb+O, by percentiles of the total energy $E$ of all final-state particles in $2.0<\eta<4.5$.

Panels~(b) and~(c) of Fig.~\ref{fig:valcent} compare the distribution of $E$ with the calorimeter energy spectrum of LHCb~\cite{LHCb:2025ixz}.
The acceptance and the response of the calorimeter are not simulated, so that the absolute energy scales cannot be compared directly.
The percentile classes do not depend on this overall scale; each spectrum is therefore divided by its own energy at the $30\%$ percentile, $E_{30\%}$, and only the shapes are compared.
Since the model covers only the $0$--$60\%$ range, the comparison is restricted to energies above that of the $57\%$ percentile.
Over the main body of the distributions, the model reproduces the shapes of the LHCb spectra well, with the largest deviations appearing in the high-energy tail (the most central classes).

Figure~\ref{fig:valflow} compares $v_2\{2\}$ and $v_3\{2\}$.
Following LHCb, two-particle correlations are formed between the sub-events $2.4<\eta<3.5$ and $4.5<\eta<5.0$, for charged particles with $0.2<p_T<3.0$~GeV and $|\boldsymbol{p}|>2$~GeV;
the pairs are taken from different oversamples of the same hydrodynamic event, which suppresses short-range non-flow correlations.
The results are shown up to $45\%$ centrality.
The model reproduces both $v_2\{2\}$ and $v_3\{2\}$ in Pb+Ar across the centrality range, while in Pb+Ne it slightly overestimates $v_2\{2\}$ and underestimates $v_3\{2\}$ in semi-central collisions;
the enhancement of $v_2\{2\}$ in Pb+Ne relative to Pb+Ar in central collisions is reasonably captured.

\bibliographystyle{elsarticle-num}
\bibliography{refs}

\end{document}